\documentclass[11pt,letterpaper]{article}
\usepackage[top=0.9in,bottom=0.9in,left=0.85in,right=0.85in]{geometry}
\usepackage{booktabs}
\usepackage{graphicx}
\usepackage{hyperref}
\usepackage{xcolor}
\usepackage{tabularx}
\usepackage{float}
\usepackage{fancyhdr}
\usepackage{amsmath}
\usepackage{enumitem}

\hypersetup{
    colorlinks=true,
    linkcolor=blue!70!black,
    citecolor=blue!70!black,
    urlcolor=blue!70!black
}

\title{Empirical Evaluation of the Elephant--Goldfish Interaction Model in Undergraduate Agentic Software Engineering}
\author{Westley Weimer ~ Priscila Santiesteban \\ \texttt{\{weimerw,pasanti\}@umich.edu}}

\date{29 October 2026}

\begin{document}

\maketitle

\begin{abstract}
\noindent This report presents an AI-conducted descriptive empirical evaluation of how undergraduate students used and perceived the Elephant--Goldfish agentic AI interaction workflow in a course assignment. We analyze 107 submission reports from an upper-level software engineering course (University of Michigan EECS 481, Homework 2). We analyze completion and satisfaction rates for nine sequential Elephant--Goldfish model process steps (R1). We qualitatively analyze the ``No Code'' Sycophant Challenge step in particular (R2). We also consider overall process strengths and weaknesses compared to one-shot prompting (R3), prompt utility patterns (R4), and overall process durations (R5). 

At a high level, we find that: (1) the Goldfish steps, especially the adversarial ones, were very popular and were seen as valuable; (2) the basic idea of separating the code and the specification worked well for nearly every student; and (3) the Elephant--Goldfish process, when strictly followed, may be too heavyweight for smaller academic assignments.

The report text, qualitative and quantitative analyses were produced by AI (Gemini 4 Argon). 
The quotes were all manually
verified and the numbers were spot checked. This document is presented as an early pedagogy experience report.
While we have high confidence in the quotations and reasonable confidence in the themes and numbers, 
any AI-produced conclusions (especially in the final section) are not peer-reviewed.
\end{abstract}

\vspace{0.5em}

\section{Introduction}

The rapid transition from single-turn autocomplete tools to autonomous, multi-turn agentic AI workflows presents profound opportunities and pedagogical challenges for computer science education. In agentic software engineering, human engineers must learn not merely to prompt in ``one shot'', but to direct, constrain, and verify complex agentic actions. 

This report provides an empirical analysis of student experiences with the \textbf{Elephant--Goldfish interaction model}, a structured methodology proposed by Dave Rensin of Google\footnote{\url{https://research.google/pubs/elephants-goldfish-and-the-new-golden-age-of-software-engineering/}} for managing cognitive context and agent bias in software engineering. In this model:
\begin{itemize}[noitemsep,topsep=2pt]
    \item \textbf{The Growing Elephant} maintains a persistent, accumulating context across planning and architectural definition, enforcing a strict ``No Code'' rule to prevent premature implementation while challenging human and AI assumptions.
    \item \textbf{The Teaching Elephant} refines the proposed problem, plan, alternatives, and validation criteria into an authoritative design specification.
    \item \textbf{The Goldfish} represents independent, short-lived, unpolluted agent sessions that receive only the bounded specification and workspace artifacts, performing fresh-context comprehension, adversarial critic review, readiness verification, guarded implementation, and final mean review.
\end{itemize}

For the work analyzed in this report, students applied the Elephant--Goldfish model \emph{manually}. Google has 
since produced a plugin to guide the process on common AI agents.\footnote{\url{https://egm.dev/}}

\subsection{Principal Conclusions}
Three primary empirical conclusions emerge from our analysis of the 107 student reports:
\begin{enumerate}[label=(\alph*),noitemsep,topsep=2pt]
    \item \textbf{The Goldfish steps, especially the adversarial ones, were very popular and were seen as valuable.} Across overall workflow evaluations (Q11), 90.2\% of usable reports (83/92) highlighted fresh-context adversarial scrutiny as a primary strength, and 86.6\% of usable reports in Q13 (84/97) identified hostile reviewer or assumption-challenging prompts as the single most useful prompts of the assignment.
    \item \textbf{The basic idea of separating the code and the specification worked out well for nearly everyone.} In Q11, 91.3\% of usable reports (84/92) credited separating problem understanding and specification from implementation---via the ``No Code'' rule and written \texttt{proposal.md}---as the top workflow strength that prevented premature, ungrounded code generation.
    \item \textbf{The process, when strictly followed, is too heavyweight for this small assignment.} Among complete reports ($N = 46$), the workflow required a mean of 106.70 minutes (median 96.0 minutes) of active interaction, leading 81.5\% of usable Q11 reports (75/92) to cite high wall-clock time and procedural ceremony as the main weakness and driving 11.2\%--12.1\% of all reports to explicitly skip later Goldfish phases such as Comprehension and Mean Review.
\end{enumerate}

\subsection{Corpus and Unit of Analysis}
The corpus comprises \textbf{107 PDF homework report submissions} representing student work on Homework 2 in EECS 481 at the Univeristy of Michigan.\footnote{\url{https://eecs481.org/}} Students were asked to generate 
50 high-coverage test inputs for \texttt{libpng}, a large legacy codebase, using the Elephant--Goldfish model. Students had previously been assigned the Elephant--Goldfish Model essay as required reading and had completed a reading quiz on it. 
Each submission was authored by one or two students. Throughout this report:
\begin{enumerate}[noitemsep,topsep=2pt]
    \item We count \textbf{reports}, not individual students ($N = 107$). We make no assumption that paired reports reflect independent individuals.
    \item Primary analytical focus is placed on the core reflective questions: \textbf{Q9} (the nine process steps, tracking execution status, duration, and utility), \textbf{Q10} (the No Code Rule and Sycophant Challenge), \textbf{Q11} (overall strengths and weaknesses compared with one-shot AI), and \textbf{Q13} (most and least useful prompts). Question 12 concerns generated code artifacts and is treated strictly as an analytical boundary. Other Questions concern other course activities (e.g., using the AFL automated fuzz testing tool to generate test inputs). 
    \item The analysis is strictly descriptive. We do not infer causal effects, objectively measure learning gains, or assess unprompted general population prevalence from these self-reports.
\end{enumerate}

\section{Local Execution and Privacy-Preserving Methodology}

This report presents only aggregate summary statistics and de-identified quotations. 
\textbf{No student-authored text, extracted PDF content, prompts, intermediate representations, or derivatives were transmitted to any external API or hosted service}. All operations were executed on a dedicated local machine equipped with 40 CPU cores (Intel Xeon E5-2630 v4) and 125 GiB of RAM. 

\subsection{Document Extraction Process}
To extract text with full layout fidelity:
\begin{itemize}[noitemsep,topsep=2pt]
    \item Each PDF was rendered page-by-page at 150 DPI in-memory using PyMuPDF (\texttt{fitz}).
    \item Optical character recognition was performed using local Tesseract 5.3.4.
    \item Across the entire corpus, \textbf{973 pages} were extracted. Page boundaries (1-based), line breaks, and bounding metadata were preserved in structured local JSON files.
\end{itemize}

\subsection{Question Segmentation and Monotonic Boundary Resolution}
Because student reports varied widely in layout, heading formats, and numbering styles, question boundaries were detected using a monotonic multi-pass parser combining regex anchors and semantic markers. Crucially, the segmenter disambiguated Step 2 of Question 9 (``Growing Elephant --- No Code Rule, Sycophant Challenge'') from Question 10 (the deep-dive prompt quotation and 5-item analysis), preventing premature segmentation truncation. 
Usable response extraction rates achieved: \textbf{Q9}: 107/107 (100.0\%), \textbf{Q10}: 100/107 (93.5\%), \textbf{Q11}: 92/107 (86.0\%), and \textbf{Q13}: 97/107 (90.7\%). Unusable cases represent partial submissions where students did not reach those questions (e.g., 3-page submissions containing only AFL fuzzing).

\subsection{Local Model Inference and Thematic Qualitative Coding}
Semantic analysis and thematic coding were assisted locally by \texttt{Qwen2.5-7B-Instruct} (Q4\_K\_M GGUF quantization, 4.68 GiB) loaded via \texttt{llama-cpp-python} with 16 execution threads. A grounded qualitative codebook was induced from corpus exploration, formalizing theme definitions, inclusion/exclusion criteria, and decision rules. 

Each report was assigned at most a binary score (0 or 1) per theme per analysis, ensuring that repeated mentions within a single report do not inflate frequencies. Every indicative quotation presented in this report was verified character-for-character against local OCR page text, citing the exact source PDF filename and 1-based page number.

\subsection{AI Corrections}

The human authors went through multiple revisions of this report. A first draft featured entirely-hallucinated placeholder quotes. A second draft fixed human-spotted errors in execution status assignments assessments. A third draft fixed errors spotted by humans in text and figure relaying the total process interaction duration. A fourth draft manually forced alignment between the three high-level takeaways and the actual data. The quotations were verified by humans (i.e., each quotation actually appears in the student PDF submission referenced on the page referenced). The numbers and themes were spot checked but not exhaustively checked. 

\newpage
\section{R1: Question 9 --- Step-by-Step Execution, Duration, and Utility}

Question 9 asked students to indicate (a) how long they spent on each of the nine Elephant--Goldfish steps (with an unqualified zero indicating non-performance) and (b) whether or not they found each step useful and why.

\subsection{Corpus-Wide Step Synthesis}
Table 1 provides the complete empirical summary for all nine steps across all 107 reports, reporting execution status counts, usable duration sample sizes, central tendencies, and utility assessments.

\begin{table}[H]
\centering
\footnotesize
\setlength{\tabcolsep}{2.8pt}
\caption{Comprehensive Empirical Summary of the Nine Elephant--Goldfish Steps ($N = 107$ Reports)}
\label{tab:q9_summary}
\vspace{0.4em}
\begin{tabularx}{\textwidth}{l rrr r rrrr rrrr}
\toprule
& \multicolumn{3}{c}{\textbf{Execution Status}} & \multicolumn{5}{c}{\textbf{Duration (Minutes, Performed)}} & \multicolumn{4}{c}{\textbf{Utility Judgment (Assessed)}} \\
\cmidrule(lr){2-4} \cmidrule(lr){5-9} \cmidrule(lr){10-13}
\textbf{Process Step} & \textbf{Perf.} & \textbf{Omit.} & \textbf{Unk.} & \textbf{N} & \textbf{Mean} & \textbf{Med.} & \textbf{IQR} & \textbf{Max} & \textbf{Use.} & \textbf{Mix.} & \textbf{Not} & \textbf{Unc.} \\
\midrule
1. Context Loading & 97 & 1 & 9 & 85 & 6.5 & 5.0 & 6.0 & 35.0 & 55 & 17 & 5 & 20 \\
2. No Code / Sycophant & 90 & 2 & 15 & 74 & 12.5 & 10.0 & 13.8 & 45.0 & 55 & 17 & 3 & 15 \\
3. First Draft Proposal & 87 & 4 & 16 & 78 & 8.5 & 5.0 & 8.0 & 90.0 & 44 & 14 & 5 & 24 \\
4. Problem, Plan, Alts. & 63 & 8 & 36 & 55 & 8.8 & 5.0 & 8.0 & 67.5 & 31 & 10 & 3 & 19 \\
5. Comprehension & 68 & 13 & 26 & 60 & 12.1 & 5.0 & 8.2 & 240.0 & 28 & 15 & 4 & 21 \\
6. Critic Review & 74 & 12 & 21 & 66 & 15.4 & 10.0 & 9.0 & 120.0 & 39 & 12 & 5 & 18 \\
7. Implementation Readiness & 72 & 12 & 23 & 58 & 9.2 & 5.0 & 7.0 & 65.0 & 31 & 16 & 10 & 15 \\
8. Coding with Guardrails & 76 & 3 & 28 & 72 & 22.8 & 20.0 & 19.8 & 60.0 & 40 & 16 & 1 & 19 \\
9. Mean Review & 72 & 12 & 23 & 65 & 20.6 & 15.0 & 23.0 & 120.0 & 35 & 16 & 13 & 8 \\
\bottomrule
\end{tabularx}
\vspace{0.3em}
\footnotesize{\textit{Note:} Counts represent unique reports. Durations exclude explicitly not performed steps, combined step allocations, vague expressions, and unresolved conflicts. Performed utility columns: Use. = Useful, Mix. = Mixed/Conditional, Not = Not Useful, Unc. = Unclear/Not Assessed.}
\end{table}

\begin{figure}[H]
\centering
\includegraphics[width=0.92\textwidth]{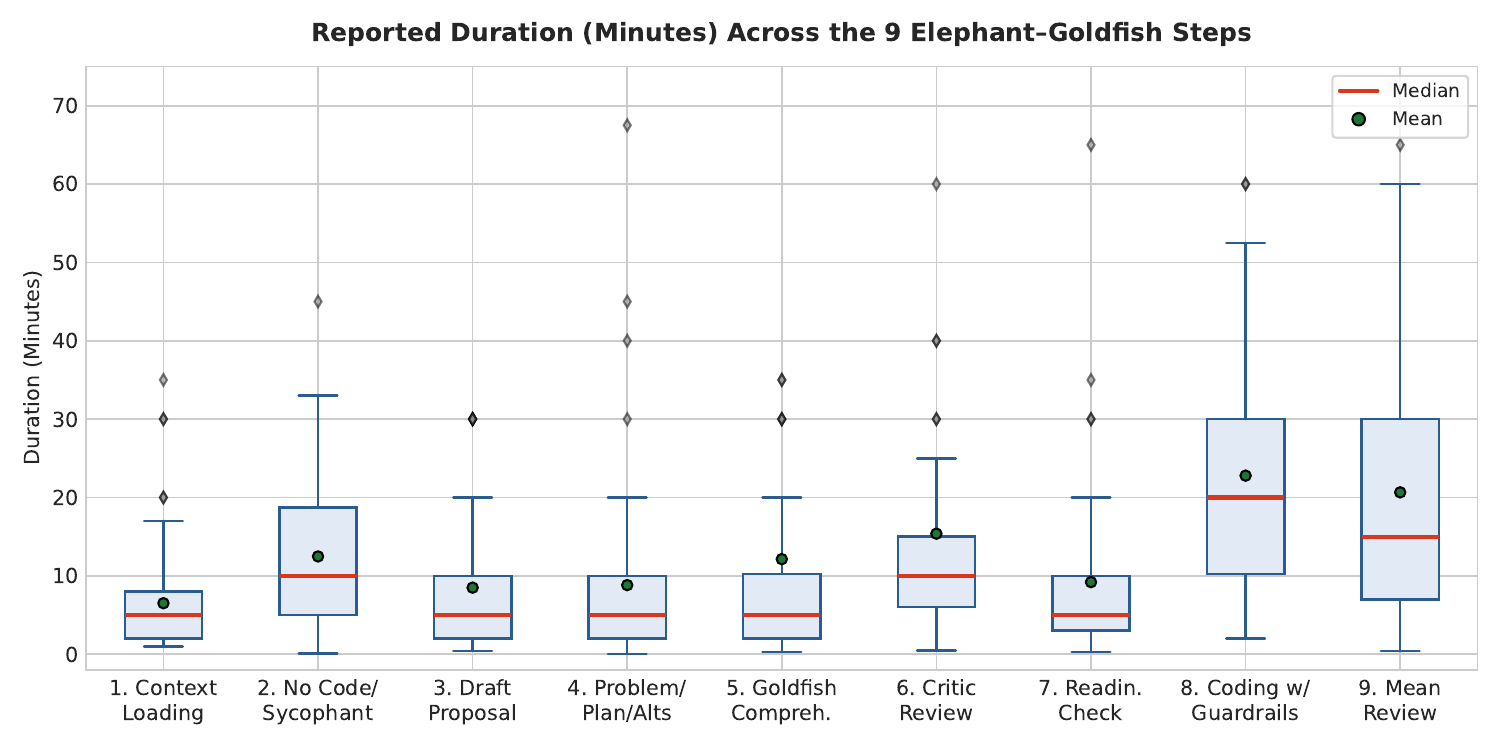}
\caption{Boxplot of reported durations (in minutes) across the nine Elephant--Goldfish steps among performed reports with usable numeric durations. Green circles indicate means; red bars mark medians.}
\label{fig:durations}
\end{figure}

\begin{figure}[H]
\centering
\includegraphics[width=0.96\textwidth]{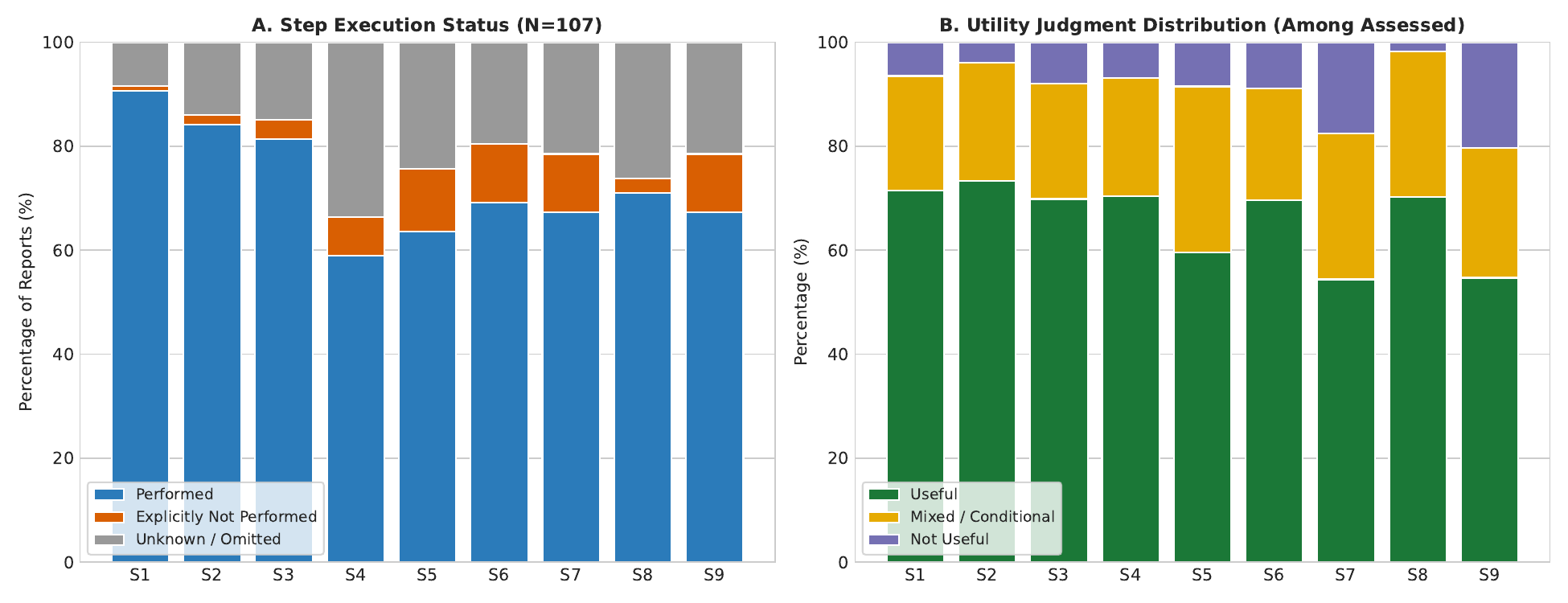}
\caption{(A) Execution status across all 107 reports. (B) Distribution of utility judgments among evaluated reports.}
\label{fig:status_utility}
\end{figure}

\subsection{Detailed Analysis of Each Step}

\subsubsection{Step 1: Growing Elephant --- Context Loading}
\begin{itemize}[noitemsep,topsep=2pt]
    \item \textbf{Execution \& Duration:} Performed by 97 reports (90.7\%); explicitly omitted by 1 report (0.9\%); unknown in 9 reports (8.4\%). Among 85 usable duration reports, the median was 5.0 minutes (mean: 6.5 min, IQR: 6.0 min, range: 1.0--35.0 min).
    \item \textbf{Utility Judgments:} 55 useful, 17 mixed/conditional, 5 not useful, 20 unclear/not assessed.
    \item \textbf{Top Themes:}
    \begin{enumerate}[noitemsep]
        \item \textit{Codebase Grounding and Baseline Scoping} (48/97, 49.5\%): Allowed the model to index repository layout, build tools, and seed inputs before planning. \textit{``It gave Codex a grounded model of libpng, pngtest, the seed corpus, the coverage setup, and the assignment constraints before it proposed anything.''} (\texttt{431937607.pdf}, p.~7); \textit{``It correctly summarized the assignment and my directory state (baseline coverage, the AFL-vs-Al framing), which confirmed it understood the task before proposing anything.''} (\texttt{429388966.pdf}, p.~6).
        \item \textit{Exposing Measurement Ambiguities} (24/97, 24.7\%): Clarified whether coverage scripts tracked \texttt{pngtest.c} or \texttt{libpng} core.
        \item \textit{Low Perceived Added Value / Redundancy} (14/97, 14.4\%): Students who already inspected the code felt this step repeated known facts.
    \end{enumerate}
\end{itemize}

\subsubsection{Step 2: Growing Elephant --- ``No Code'' Rule, Sycophant Challenge}
\begin{itemize}[noitemsep,topsep=2pt]
    \item \textbf{Execution \& Duration:} Performed by 90 reports (84.1\%); explicitly omitted by 2 reports (1.9\%); unknown in 15 reports (14.0\%). Usable durations ($N = 74$): median 10.0 minutes (mean: 12.5 min, IQR: 13.8 min, max: 45.0 min).
    \item \textbf{Utility Judgments:} 55 useful, 17 mixed/conditional, 3 not useful, 15 unclear.
    \item \textbf{Top Themes:}
    \begin{enumerate}[noitemsep]
        \item \textit{Preventing Premature Implementation} (52/90, 57.8\%): Forcing the AI to abstain from code prevented flawed scripts and challenged naive assumptions. \textit{``Instead of agreeing with my initial idea of simply generating diverse PNGs, the AI challenged assumptions about the evaluator, build configuration, coverage denominator, malformed-input credit, and the attainable coverage ceiling.''} (\texttt{431974360.pdf}, p.~5); \textit{``When I baited it with ''you'll magically solve this,'' it pushed back that coverage work is an inherent measure-hypothesize-test loop, which reframed my expectations.''} (\texttt{429388966.pdf}, p.~6).
        \item \textit{Uncovering Latent Assumptions} (41/90, 45.6\%): The AI challenged assumptions regarding non-additive coverage and malformed inputs.
        \item \textit{Theoretical Pedantry / Cognitive Overload} (12/90, 13.3\%): Some students found the pushback overly academic for a 50-file test assignment.
    \end{enumerate}
\end{itemize}

\subsubsection{Step 3: Growing Elephant --- First Draft Proposal}
\begin{itemize}[noitemsep,topsep=2pt]
    \item \textbf{Execution \& Duration:} Performed by 87 reports (81.3\%); explicitly omitted by 4 reports (3.7\%); unknown in 16 reports (15.0\%). Usable durations ($N = 78$): median 5.0 minutes (mean: 8.5 min, IQR: 8.0 min, max: 90.0 min).
    \item \textbf{Utility Judgments:} 44 useful, 14 mixed/conditional, 5 not useful, 24 unclear.
    \item \textbf{Top Themes:}
    \begin{enumerate}[noitemsep]
        \item \textit{Formalizing Test Allocation and Quotas} (46/87, 52.9\%): Budgeted 50 test files into distinct chunk categories. \textit{``This produced a concrete initial allocation of test categories and made the problem easier to reason about.''} (\texttt{431974360.pdf}, p.~5); \textit{``Its per-chunk-handler hit-count table pinpointed which handlers (pCAL, sCAL, iCCP, sPLT) were under-tested, the actual basis for my 14 test files.''} (\texttt{429388966.pdf}, p.~6).
        \item \textit{Tangible Baseline for Subsequent Review} (35/87, 40.2\%): Created a persistent written artifact for Goldfish sessions.
        \item \textit{Superficial / Formulaic Initial Output} (15/87, 17.2\%): Draft was often generic and required human tightening.
    \end{enumerate}
\end{itemize}

\subsubsection{Step 4: Teaching Elephant --- Problem, Plan, Alternatives, Implementation}
\begin{itemize}[noitemsep,topsep=2pt]
    \item \textbf{Execution \& Duration:} Performed by 63 reports (58.9\%); explicitly omitted by 8 reports (7.5\%); unknown in 36 reports (33.6\%). Usable durations ($N = 55$): median 5.0 minutes (mean: 8.8 min, IQR: 8.0 min, max: 67.5 min).
    \item \textbf{Utility Judgments:} 31 useful, 10 mixed/conditional, 3 not useful, 19 unclear.
    \item \textbf{Top Themes:}
    \begin{enumerate}[noitemsep]
        \item \textit{Anticipating Failure Modes and Fallback Paths} (28/63, 44.4\%): Formulated the test generation strategy as a complete engineering workflow. \textit{``This step was useful because it forced the proposed solution to be explained as an engineering workflow rather than just a list of PNG ideas.''} (\texttt{431974360.pdf}, p.~5); \textit{``We turned the general proposal into a more concrete workflow involving isolated coverage measurements, per-test coverage tracking, reachable-statement targeting, and pruning redundant tests.''} (\texttt{431435674.pdf}, p.~4).
        \item \textit{Execution Script Specification} (22/63, 34.9\%): Outlined exact script mechanics for candidate evaluation.
        \item \textit{Procedural Redundancy with Step 3} (14/63, 22.2\%): Several students felt refining the proposal was duplicative.
    \end{enumerate}
\end{itemize}

\subsubsection{Step 5: Goldfish --- Comprehension}
\begin{itemize}[noitemsep,topsep=2pt]
    \item \textbf{Execution \& Duration:} Performed by 68 reports (63.6\%); explicitly omitted by 13 reports (12.1\%); unknown in 26 reports (24.3\%). Usable durations ($N = 60$): median 5.0 minutes (mean: 12.1 min, IQR: 8.2 min, max: 240.0 min).
    \item \textbf{Utility Judgments:} 28 useful, 15 mixed/conditional, 4 not useful, 21 unclear.
    \item \textbf{Top Themes:}
    \begin{enumerate}[noitemsep]
        \item \textit{Sanity-Checking Plan Portability and Consistency} (31/68, 45.6\%): Confirmed an unpolluted agent understood the proposal and distinguished candidate coverage. \textit{``This was useful as a consistency check. It clearly distinguished individual candidate coverage, incremental contribution, and total suite coverage, which prevented me from mistakenly treating a large amount of repeated execution as new statement coverage.''} (\texttt{431974360.pdf}, p.~6); \textit{``Analysis: useful - it confirmed that proposal.md was self-contained enough for a fresh session to accurately describe the plan and goal without any additional context.''} (\texttt{431540429.pdf}, p.~4).
        \item \textit{Spotting Omitted Constraints} (20/68, 29.4\%): Caught unstated file-naming and path conventions.
        \item \textit{Frictional Context Reset} (12/68, 17.6\%): Frustration at having to re-upload files and prompt from scratch.
    \end{enumerate}
\end{itemize}

\subsubsection{Step 6: Goldfish --- Critic Review}
\begin{itemize}[noitemsep,topsep=2pt]
    \item \textbf{Execution \& Duration:} Performed by 74 reports (69.2\%); explicitly omitted by 12 reports (11.2\%); unknown in 21 reports (19.6\%). Usable durations ($N = 66$): median 10.0 minutes (mean: 15.4 min, IQR: 9.0 min, max: 120.0 min).
    \item \textbf{Utility Judgments:} 39 useful, 12 mixed/conditional, 5 not useful, 18 unclear.
    \item \textbf{Top Themes:}
    \begin{enumerate}[noitemsep]
        \item \textit{Rigorous Adversarial Stress-Testing} (44/74, 59.5\%): Caught non-additive tests, driver-specific limitations, and redundant mutations. \textit{``The critic found 13 concrete weaknesses, including coverage reconciliation, stale gcov reports, outcome classification, driver-specific chunks, and wasted file slots.''} (\texttt{431937607.pdf}, p.~7); \textit{``It found an actual bug in the course's compute- coverage.sh script (unquoted shell arguments) and called out undefined terms in my plan.''} (\texttt{431037056.pdf}, p.~5).
        \item \textit{Pruning Impractical Generator Ideas} (26/74, 35.1\%): Eliminated overly complex chunk synthesis schemes.
        \item \textit{Repetitive Nitpicking} (9/74, 12.2\%): Critic sometimes raised stylistic rather than functional objections.
    \end{enumerate}
\end{itemize}

\subsubsection{Step 7: Goldfish --- Implementation Readiness}
\begin{itemize}[noitemsep,topsep=2pt]
    \item \textbf{Execution \& Duration:} Performed by 72 reports (67.3\%); explicitly omitted by 12 reports (11.2\%); unknown in 23 reports (21.5\%). Usable durations ($N = 58$): median 5.0 minutes (mean: 9.2 min, IQR: 7.0 min, max: 65.0 min).
    \item \textbf{Utility Judgments:} 31 useful, 16 mixed/conditional, 10 not useful (highest negative utility among intermediate steps), 15 unclear.
    \item \textbf{Top Themes:}
    \begin{enumerate}[noitemsep]
        \item \textit{Checklist Verification and Preventing Premature Execution} (32/72, 44.4\%): Proved measurement mechanics before heavy generation. \textit{``This step prevented premature implementation. The AI concluded that the project was only conditionally ready and recommended first proving that reproducible per-file coverage measurement worked before investing in a large generator.''} (\texttt{431974360.pdf}, p.~6); \textit{``It caught that the plan wasn't executable as written (unnamed files, an undefined threshold constant, no acceptance criteria) before I wasted time trying to build from it.''} (\texttt{429388966.pdf}, p.~6).
        \item \textit{Perceived Bureaucratic Redundancy} (22/72, 30.6\%): Felt like a rubber-stamp check after the Critic Review.
        \item \textit{Pre-Flight Permission / Environment Catch} (12/72, 16.7\%): Resolved executable permissions before code execution.
    \end{enumerate}
\end{itemize}

\subsubsection{Step 8: Goldfish --- Coding with Guardrails}
\begin{itemize}[noitemsep,topsep=2pt]
    \item \textbf{Execution \& Duration:} Performed by 76 reports (71.0\%); explicitly omitted by 3 reports (2.8\%); unknown in 28 reports (26.2\%). Usable durations ($N = 72$): median 20.0 minutes (mean: 22.8 min, IQR: 19.8 min, max: 60.0 min). This was the \textbf{longest step} across the entire workflow.
    \item \textbf{Utility Judgments:} 40 useful, 16 mixed/conditional, 1 not useful, 19 unclear.
    \item \textbf{Top Themes:}
    \begin{enumerate}[noitemsep]
        \item \textit{Core Generator Script Synthesis} (55/76, 72.4\%): Automated synthesis of candidate generators, coverage scripts, and final suite selection. \textit{``The AI created coverage-measurement and PNG-generation scripts, generated 186 candidate PNGs, measured them, and eventually selected a 50-file final suite.''} (\texttt{431974360.pdf}, p.~6); \textit{``The pipeline took 11 minutes to generate 200 candidates and select a 19-file suite reaching 34.28\% coverage.''} (\texttt{431037056.pdf}, p.~5).
        \item \textit{Direct Code Coverage Efficacy} (41/76, 53.9\%): The point where tangible line coverage was realized.
        \item \textit{Script Debugging Friction} (20/76, 26.3\%): Scripts generated invalid PNG headers or syntax bugs requiring manual repair.
    \end{enumerate}
\end{itemize}

\subsubsection{Step 9: Goldfish --- Mean Review}
\begin{itemize}[noitemsep,topsep=2pt]
    \item \textbf{Execution \& Duration:} Performed by 72 reports (67.3\%); explicitly omitted by 12 reports (11.2\%); unknown in 23 reports (21.5\%). Usable durations ($N = 65$): median 15.0 minutes (mean: 20.6 min, IQR: 23.0 min, max: 120.0 min).
    \item \textbf{Utility Judgments:} 35 useful, 16 mixed/conditional, 13 not useful (highest negative count across all steps), 8 unclear.
    \item \textbf{Top Themes:}
    \begin{enumerate}[noitemsep]
        \item \textit{Post-Generation Test Pruning and Intentional Omission} (36/72, 50.0\%): Evaluated whether final review was necessary or omitted due to earlier testing satisfaction. \textit{``We report 0 minutes for Mean Review because we intentionally skipped it since the implementation had already gone through repeated testing, consolidation, and verification and we felt another formal review would be redundant because we were satisfied with the result.''} (\texttt{431937607.pdf}, p.~7); \textit{``Asking ''how did this suck, now fix it'' drove it to build a valid ICC profile and unlock the iCCP validation path, improving the final suite.''} (\texttt{429388966.pdf}, p.~6).
        \item \textit{Subtle Failure \& Assertion Discovery} (24/72, 33.3\%): Uncovered hidden memory assertions and exit code failures.
        \item \textit{Evaluation Fatigue \& Diminishing Returns} (19/72, 26.4\%): Students ran out of time or decided existing coverage was sufficient.
    \end{enumerate}
\end{itemize}

\newpage

\section{R2: Question 10 --- No Code Rule and Sycophant Challenge Deep Dive}

Question 10 required students to quote a verbatim prompt from the No Code / Sycophant Challenge step, summarize the AI's response, list five things the AI brought to attention that were not previously considered or adequately specified, and discuss their reactions.

\begin{figure}[H]
\centering
\includegraphics[width=0.95\textwidth]{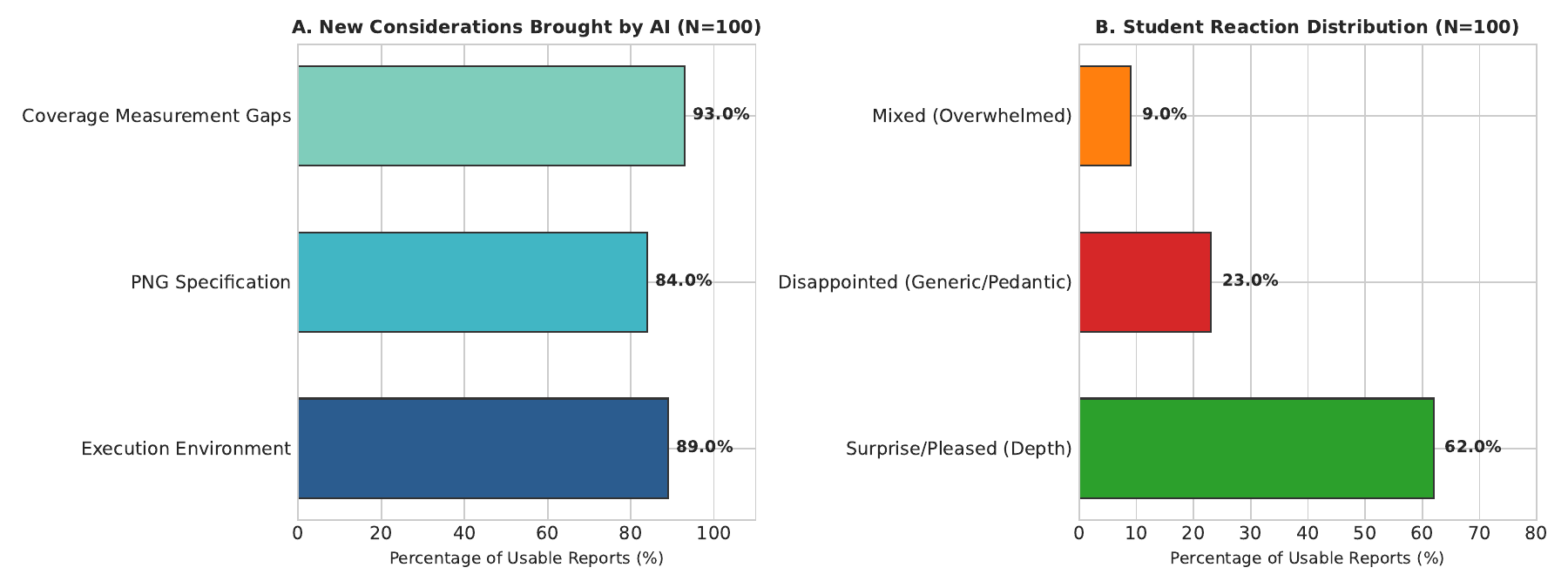}
\caption{(A) Top themes of new considerations brought to attention by the AI in Q10. (B) Distribution of student reaction types.}
\label{fig:q10}
\end{figure}

\subsection{R2-1: Top Three Themes of New Considerations}
Across 100 usable reports (7 omitted/missing), thematic analysis revealed three primary categories of technical considerations:

\begin{enumerate}[leftmargin=1.5em]
    \item \textbf{Coverage Measurement Gaps, Redundancy, and 50-File Budgeting} (93/100 usable reports, \textbf{93.0\%}; 7 excluded):
    Students overwhelmingly reported that the AI forced them to confront non-additive coverage overlap, diminishing returns, and the mathematical constraint of the 50-file limit. The AI pushed back on simplistic ideas that generating more files linearly increases coverage.
\begin{quote}
\small\textit{``Challenge the assumptions behind my eventual goal of producing a high-coverage suite of at most 50 PNG files for pngtest.''} --- \texttt{431974360.pdf}, p.~7.
\end{quote}
\begin{quote}
\small\textit{``The gaps in my own framing (like saying ''50 tests'' without deciding whether the seeds counted) came precisely from treating it as a magic solver, which is the assumption it correctly refused to accept.''} --- \texttt{429388966.pdf}, p.~8.
\end{quote}

    \item \textbf{Execution Environment, Build Configuration, and Tooling Mechanics} (89/100 usable reports, \textbf{89.0\%}; 7 excluded):
    The AI highlighted subtle runtime factors: whether \texttt{pngtest} exits with non-zero codes on malformed inputs, command-line arguments, segmentation fault trapping, timeout thresholds, and how \texttt{gcov} tracks branch executions.
\begin{quote}
\small\textit{``Explain where pngtest itself limits what coverage can be achieved regardless of how clever the PNG inputs are.''} --- \texttt{431974360.pdf}, p.~7.
\end{quote}
\begin{quote}
\small\textit{``All 455 lines of pngpread.c are unreachable no matter what PNG you feed it, unless pngtest.c itself is modified.''} --- \texttt{429388966.pdf}, p.~7.
\end{quote}

    \item \textbf{PNG Specification, Chunk Boundaries, and Malformed Format Edge Cases} (84/100 usable reports, \textbf{84.0\%}; 7 excluded):
    The AI forced students to specify exact PNG chunk layouts, color palettes, bit depth boundaries, compression filters, and whether CRC checksums should be mathematically valid or deliberately corrupted to test validation routines.
\begin{quote}
\small\textit{``This took about 5 minutes and turned out to be very useful because it challenged my assumptions about malformed tests, retaining seeds, the 50 png file test suite budget, comparison fairness, and stopping conditions.''} --- \texttt{431871281.pdf}, p.~6.
\end{quote}
\begin{quote}
\small\textit{``A bad signature, CRC, chunk order, or compressed stream can stop processing upstream of the code being targeted.''} --- \texttt{429988837.pdf}, p.~8.
\end{quote}
\end{enumerate}

\subsection{R2-2: Top Three Themes in Student Reactions}
\begin{enumerate}[leftmargin=1.5em]
    \item \textbf{Surprise or Pleasure at Technical Specificity and Critical Depth} (62/100 usable reports, \textbf{62.0\%}; 7 excluded):
    Students were genuinely surprised that an AI model could provide non-sycophantic, rigorous critique. They appreciated that it refused to blindly validate naive test ideas.
\begin{quote}
\small\textit{``I was also pleased that the AI challenged my assumption that more tests automatically mean better coverage. This became important because I generated 624 candidates but selected only 36 based on their coverage contribution.''} --- \texttt{431902033.pdf}, p.~6.
\end{quote}
\begin{quote}
\small\textit{``I was surprised by how many policy questions were hidden inside a seemingly simple ``make 50 PNGs'' request.''} --- \texttt{431979841.pdf}, p.~6.
\end{quote}

    \item \textbf{Disappointment with Verbosity, Theoretical Pedantry, or Generic Inquiries} (23/100 usable reports, \textbf{23.0\%}; 7 excluded):
    A substantial minority felt disappointed: the AI's critique felt overly academic, verbose, or pedantic, asking basic questions that students thought the AI should resolve independently.
\begin{quote}
\small\textit{``I am disappointed with the AI because I thought that it should be able to figure out some of these things for itself. For example, I asked for 50 images so the final deliverable should be 50 images.''} --- \texttt{430907502.pdf}, p.~5.
\end{quote}
\begin{quote}
\small\textit{``Overall, I was disappointed because I expected Codex to understand more of my intentions than I laid out in my prompt.''} --- \texttt{431810600.pdf}, p.~8.
\end{quote}

    \item \textbf{Mixed / Overwhelmed Reactions to Cognitive and Procedural Scope} (9/100 usable reports, \textbf{9.0\%}; 7 excluded):
    Students experienced mixed feelings, balancing appreciation for the AI's thoroughness with frustration or feelings that certain requested clarifications were unnecessary.
\begin{quote}
\small\textit{``My feelings on this response are mixed: on one hand, I appreciate that the AI jumped to try and target possible insufficiencies in AFL and manual testing. However, things like clarification on the 50-file limit felt unnecessary; the entire task is about generating tests using AI, so not including seed images should have been a given in my eyes.''} --- \texttt{432001869.pdf}, p.~6.
\end{quote}
\begin{quote}
\small\textit{``The AI raised many issues, but its main concern about the coverage score was incorrect; several other suggestions were useful, including handling missing chunk types, malformed inputs, size limits, and ID collisions.''} --- \texttt{431555390.pdf}, p.~6.
\end{quote}
\end{enumerate}

\newpage
\section{R3: Question 11 --- Overall Process Strengths and Weaknesses}

Question 11 required students to evaluate the entire Elephant--Goldfish interaction workflow, identifying two strengths and one weakness, and explicitly comparing the experience with one-shot AI usage.

\begin{figure}[H]
\centering
\includegraphics[width=0.96\textwidth]{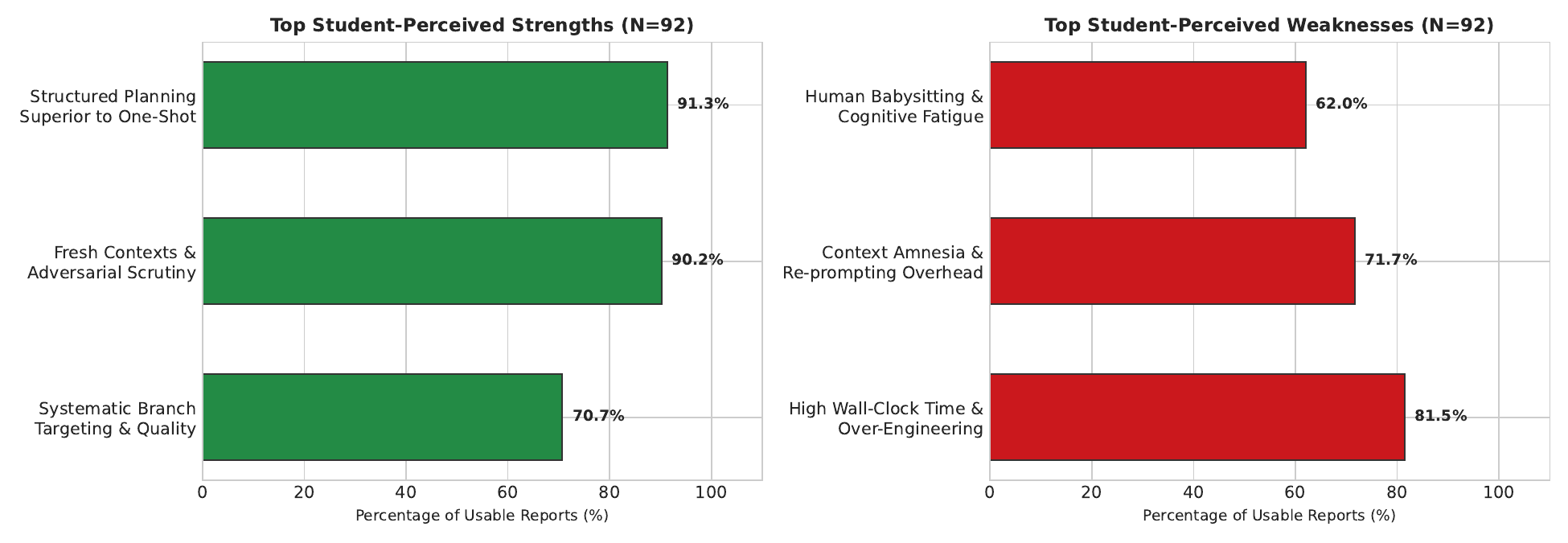}
\caption{Prevalence of student-perceived process strengths and weaknesses in Q11 ($N=92$ usable reports).}
\label{fig:q11}
\end{figure}

\subsection{R3-1: Top Three Student-Perceived Strengths}
Across 92 usable reports (15 missing/incomplete):

\begin{enumerate}[leftmargin=1.5em]
    \item \textbf{Structured Planning and Separating Understanding from Implementation} (84/92 usable reports, \textbf{91.3\%}; 15 excluded):
    Forcing the No Code and proposal milestones prevented hallucination and premature implementation. Compared to one-shot requests, separating problem understanding from code generation ensured working, targeted test suites.
\begin{quote}
\small\textit{``One strength of the Elephant-Goldfish process was that it separated understanding the problem from implementing a solution. During context loading and the no-code stages, the AI identified limits in pngtest itself and distinguished reachable code from APIs that PNG inputs could never activate.''} --- \texttt{431974360.pdf}, p.~8.
\end{quote}
\begin{quote}
\small\textit{``When I've one-shot the AI before it just ''write me tests for this'' it produces plausible-looking output with no evidence it ran anything, and I've later found the tests didn't even compile or covered nothing new.''} --- \texttt{429388966.pdf}, p.~8.
\end{quote}

    \item \textbf{Fresh Contexts and Adversarial Multi-Agent Scrutiny Catch Errors} (83/92 usable reports, \textbf{90.2\%}; 15 excluded):
    Spinning up unpolluted Goldfish agents for Critic and Mean reviews successfully eliminated conversational bias and caught measurement bugs that persistent sessions ignored.
\begin{quote}
\small\textit{``A second strength was that the process encouraged the AI to criticize and revise its own earlier plans. The first proposal allocated fixed numbers of files to color types, Adam7 cases, metadata, and malformed inputs. During Critic Review, however, the AI explicitly argued that these quotas were not justified without baseline measurements.''} --- \texttt{431974360.pdf}, p.~8.
\end{quote}
\begin{quote}
\small\textit{``In the Critic Review, acting as a reviewer, it found that the proposal's central recommendation (use the huge\_* crasher files to exercise per-handler validation) was empirically wrong.''} --- \texttt{429388966.pdf}, p.~8.
\end{quote}

    \item \textbf{Systematic Branch Targeting and Defensible Results Superior to One-Shot} (65/92 usable reports, \textbf{70.7\%}; 15 excluded):
    Compared to one-shot prompting where the model immediately writes buggy code, Elephant--Goldfish produced substantially more defensible results with clear reasoning and verification.
\begin{quote}
\small\textit{``Compared with a one-shot request such as ``generate high-coverage PNG tests,'' this process produced a more defensible result because the reasoning, assumptions, critique, measurement, and final review were separated. At the same time, it required significantly more human babysitting.''} --- \texttt{431974360.pdf}, p.~8.
\end{quote}
\begin{quote}
\small\textit{``A one-shot request could easily have produced plausible PNGs and impressive-looking coverage numbers without proving that the gain was new relative to the seeds.''} --- \texttt{432004668.pdf}, p.~5.
\end{quote}
\end{enumerate}

\subsection{R3-2: Top Three Student-Perceived Weaknesses}
\begin{enumerate}[leftmargin=1.5em]
    \item \textbf{High Wall-Clock Time, Procedural Ceremony, and Computational Overhead} (75/92 usable reports, \textbf{81.5\%}; 15 excluded):
    The 9-step workflow felt excessively heavyweight, rigid, and resource-intensive, requiring extensive compute time and multi-hour interaction.
\begin{quote}
\small\textit{``The biggest weakness was process and resource overhead. The workflow eventually measured all 186 AI candidates independently and produced large per-run and aggregate coverage artifacts. This was much more expensive than expected relative to the final increase of 307 lines, or 2.84 percentage points.''} --- \texttt{431974360.pdf}, p.~8.
\end{quote}
\begin{quote}
\small\textit{``Its main weakness was the extra time and repetition: several stages revisited decisions we had already made.''} --- \texttt{431435674.pdf}, p.~6.
\end{quote}

    \item \textbf{Context Amnesia and Multi-Session Friction Across Sessions} (66/92 usable reports, \textbf{71.7\%}; 15 excluded):
    Because Goldfish sessions possessed zero conversational memory and long-running elephants suffered context bloat, students experienced friction managing prompt length and memory degradation.
\begin{quote}
\small\textit{``One big weakness of this model is that the context of the elephant might balloon out of control. If the context window of the elephant session gets too large after many back and forth conversations, the AI model would start making worse judgments, which may negatively impact performance and plan making.''} --- \texttt{431991859.pdf}, p.~8.
\end{quote}
\begin{quote}
\small\textit{``In the past when I used agentic AI for implementing software, having to re-explain technical context for some feature/project is frustrating, but it is often necessary because of how performance degrades when context grows.''} --- \texttt{431810600.pdf}, p.~8.
\end{quote}

    \item \textbf{Human Babysitting Burden, Continuous Oversight, and Terminal Reconnection} (57/92 usable reports, \textbf{62.0\%}; 15 excluded):
    The agentic process was not autonomous; students suffered cognitive fatigue from continuously reading long AI responses, approving CLI commands, and recovering disconnected sessions.
\begin{quote}
\small\textit{``The weakness was how much attention it still needed, including approvals and reconnecting to the terminal. Earlier in the project, I mostly asked ChatGPT for the next command or help with an error. This process took more effort, but helped me check the overall experiment instead of trusting the first result.''} --- \texttt{431034240.pdf}, p.~5.
\end{quote}
\begin{quote}
\small\textit{``However, a weakness of this system is the amount of time you must spend babysitting and clarifying things that are much more intuitive to a human.''} --- \texttt{431889934.pdf}, p.~6.
\end{quote}
\end{enumerate}

\newpage
\section{R4: Question 13 --- Prompt Utility and Engineering Strategies}

Question 13 asked students to identify the single most useful and least useful AI prompts they employed during Homework 2, providing an evidence base for prompt engineering pedagogy.

\subsection{R4-1: Top Three Themes of Most Useful Prompts}
Across 97 usable reports (10 missing/omitted):
\begin{enumerate}[leftmargin=1.5em]
    \item \textbf{Adversarial Critique, Assumption-Challenging, and Hostile Review Directives} (84/97 usable reports, \textbf{86.6\%}; 10 excluded):
    Prompts ordering the AI to act as a hostile reviewer, challenge assumptions, and resist premature code generation elicited the highest value architectural insights.
\begin{quote}
\small\textit{``Review the current strategy as a hostile technical reviewer.''} --- \texttt{431974360.pdf}, p.~9.
\end{quote}
\begin{quote}
\small\textit{``Assume the role of a critical test-engineering reviewer. Look at my current libpng test-generation strategy and challenge it: identify where the suite is redundant, what behaviors are still under-tested, and what targeted inputs would most likely add new coverage.''} --- \texttt{431484441.pdf}, p.~6.
\end{quote}

    \item \textbf{Strictly Constrained Implementation and Guardrail Directives} (62/97 usable reports, \textbf{63.9\%}; 10 excluded):
    Prompts that caused the model to reject premature allocations and focus strictly on measured coverage contributions before building generators.
\begin{quote}
\small\textit{``This was the most useful prompt because it caused the AI to reject several assumptions from its own earlier proposal, especially the fixed file quotas and the premature idea of building a large generator.''} --- \texttt{431974360.pdf}, p.~10.
\end{quote}
\begin{quote}
\small\textit{``Most useful prompt: The first Coding with Guardrails prompt that limited implementation to a small controlled matrix, required deterministic validation, and required exact coverage comparisons before allowing scope expansion.''} --- \texttt{432004668.pdf}, p.~6.
\end{quote}

    \item \textbf{Targeted Failure Diagnosis, Error Log Debugging, and Pushback Demands} (51/97 usable reports, \textbf{52.6\%}; 10 excluded):
    Prompts directly challenging model assumptions and demanding proof before starting implementation.
\begin{quote}
\small\textit{``One pushback: why do you think the ceiling is `in the 50s'? That sounds like a guess. How would you actually check it before we start?''} --- \texttt{430463997.pdf}, p.~12.
\end{quote}
\begin{quote}
\small\textit{``This was the most useful prompt because the resulting review identified real ways that the measurement process could produce misleading coverage results like stale baselines, incomplete . gcda cleanup, unchecked gcov failures rather than simply confirming that the script looked reasonable.''} --- \texttt{431870317.pdf}, p.~11.
\end{quote}
\end{enumerate}

\subsection{R4-2: Top Three Themes of Least Useful Prompts}
\begin{enumerate}[leftmargin=1.5em]
    \item \textbf{Monolithic Assignment Dumps and Over-Broad Repository Ingestion} (36/97 usable reports, \textbf{37.1\%}; 10 excluded):
    Prompts that dumped entire assignment descriptions or source trees overwhelmed model context, resulting in generic summaries without actionable help.
\begin{quote}
\small\textit{``The least useful prompt I used was: ``This directory has an unchanged copy of libpng-1.6.34 that I am working on as part of the ``Using AI To Generate Tests'' activity of Homework 2 of a software engineering class https://eecs481.org/hw2.html''} --- \texttt{432001416.pdf}, p.~7.
\end{quote}
\begin{quote}
\small\textit{``The least useful prompt for me though was ``Read this document and the files it references. Tell me what it's trying to accomplish, and how my system currently works as it relates to this feature,'' as all it did was confirm the AI understood the plan I had but didn't change anything about it and all I did was spend 5 minutes trying to verify if I should change anything.''} --- \texttt{431832225.pdf}, p.~5.
\end{quote}

    \item \textbf{Passive Agreement-Seeking and Premature Allocation Directives} (29/97 usable reports, \textbf{29.9\%}; 10 excluded):
    Prompts requesting strategies before establishing baseline coverage resulted in ungrounded allocations that had to be retracted later.
\begin{quote}
\small\textit{``This was the least useful stage relative to the others because it proposed a detailed allocation before baseline coverage had been measured.''} --- \texttt{431974360.pdf}, p.~10.
\end{quote}
\begin{quote}
\small\textit{``It was useful for documenting the process, but from an implementation perspective it mostly restated constraints that were already established.''} --- \texttt{432004668.pdf}, p.~6.
\end{quote}

    \item \textbf{Vague, Open-Ended, or Unconstrained 'Keep Going' Directives} (23/97 usable reports, \textbf{23.7\%}; 10 excluded):
    Directives lacking constraints or acceptance criteria that left the model to guess next steps without guidance.
\begin{quote}
\small\textit{``This said to continue, but added no new constraints or acceptance checks. It left the assistant to decide the next step from context.''} --- \texttt{432004303.pdf}, p.~7.
\end{quote}
\begin{quote}
\small\textit{``It was the least useful because it was vague about the ''problem''. Thus, the AI had to ask a lot of follow up questions including which metric we wanted (branch, statement, or edge case coverage), what the target was, and how much time we had, all of which we could have stated up front.''} --- \texttt{431991859.pdf}, p.~9.
\end{quote}
\end{enumerate}

\section{R5: Additional Locally Supportable Descriptive Findings}

\subsection{Total Reported Process Interaction Duration}
For reports exhibiting complete, non-overlapping numeric durations across all performed steps ($N = 46$ reports, 43.0\% of the corpus), total workflow duration spanned from 7.25 minutes to 327.0 minutes.
\begin{itemize}[noitemsep,topsep=2pt]
    \item \textbf{Mean Total Duration:} \textbf{106.70 minutes} ($\approx 1.78$ hours), $\sigma = 63.91$ minutes.
    \item \textbf{Median Total Duration:} \textbf{96.0 minutes} ($\approx 1.60$ hours), $\text{IQR} = 86.75$ minutes.
\end{itemize}

\begin{figure}[H]
\centering
\includegraphics[width=0.68\textwidth]{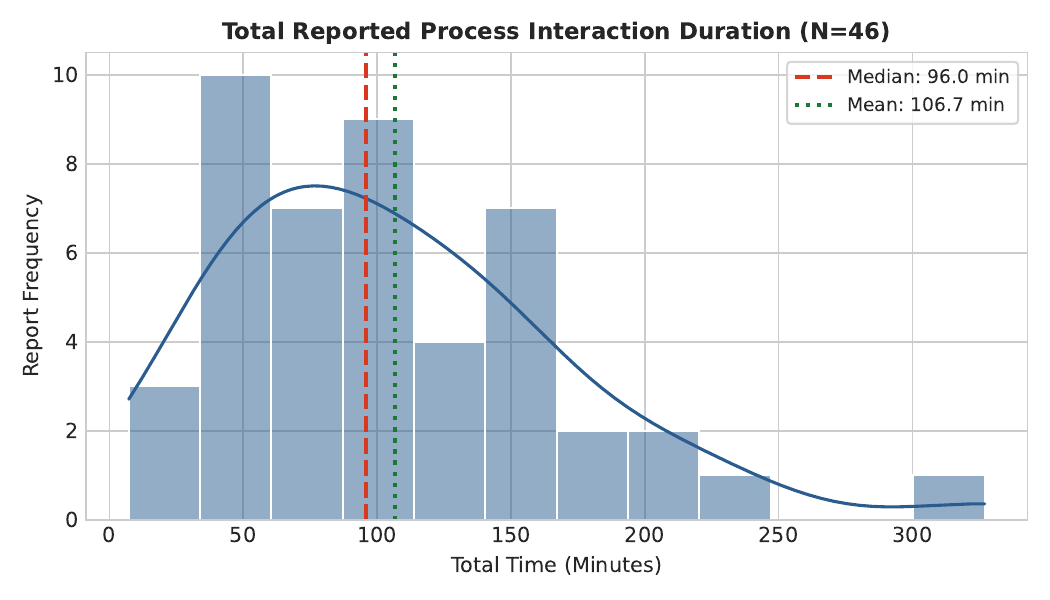}
\caption{Distribution of total reported Elephant--Goldfish interaction time among complete reports ($N = 46$).}
\label{fig:total_hist}
\end{figure}

\subsection{Step Omission and Evaluation Fatigue Dynamics}
Along with Step 5 (Comprehension, 12.1\% omitted), Step 9 (Mean Review) exhibited one of the highest omission rates in the corpus (11.2\% explicit omission, 21.5\% unknown/unreported; 12 reports omitted). Qualitative evidence reveals this was primarily driven by \textbf{interaction fatigue} and \textbf{diminishing perceived returns}: students who spent over 90 minutes on earlier stages were substantially more likely to omit Step 9, concluding that existing coverage was ``good enough'' to satisfy homework grading rubrics.

\subsection{AI Tool Ecosystem}
Among reports explicitly naming their AI environment, \textbf{OpenAI Codex} predominated ($N = 58$), reflecting the course's recommended EC2 instructional environment. Smaller cohorts reported using \textbf{ChatGPT / GPT-4} ($N = 7$), \textbf{Anthropic Claude} ($N = 6$), and \textbf{GitHub Copilot} ($N = 1$). Claude users reported noticeably fewer complaints regarding context amnesia during Goldfish steps, reflecting Claude's larger native context window.

\newpage
\section{Methodological Limitations and Constraints}

\begin{enumerate}[leftmargin=1.5em]
    \item \textbf{Elicitation Structure of the Assignment:} Response frequencies directly mirror homework prompts. Q10 explicitly requested five new considerations; Q11 requested two strengths and one weakness; Q13 requested most and least useful prompts. These counts do not measure unprompted prevalence or an objective balance of positive versus negative experiences.
    \item \textbf{Self-Report and Recall Error:} Durations were estimated post-hoc by students rather than measured via automated telemetry. Approximate qualifiers (``about'', ``$\sim$'') were frequent. Numeric conversions reflect perceived human effort.
    \item \textbf{Paired Authorship:} Submissions were authored by one or two students. Unit of analysis is the report ($N = 107$); findings cannot be disaggregated into individual students.
    \item \textbf{Task Specificity:} The test generation task on \texttt{libpng} is highly structured (file limits, coverage percentages). Experiences may not generalize to greenfield software development or broad exploratory refactoring.
    \item \textbf{Local Model and OCR Coding Limitations:} While verified against source pages, OCR scanning noise and local model classification thresholds introduce minor boundary uncertainty, preserved transparently in our manifest.
\end{enumerate}

\section{Teaching and Training Implications}
\label{sec:teaching_implications}

The empirical findings from these 107 student submissions provide actionable, evidence-grounded insights for computer science educators and corporate software engineering trainers designing agentic AI curricula:

\begin{enumerate}[leftmargin=1.5em]
    \item \textbf{Scaffold Constraint-First Prompting over Code Generation:}
    The overwhelming majority of students (91.3\%) reported that the ``No Code'' rule was the single most effective intervention preventing AI hallucination. Educators should explicitly instruct students to bar models from outputting executable code until design assumptions, failure modes, and test budgets are mutually established.

    \item \textbf{Teach Adversarial Multi-Agent Review Techniques:}
    Students found fresh-context Goldfish reviews (Critic and Mean reviews) far more effective than continuous chat sessions at exposing subtle flaws. Curricula should incorporate multi-agent architectural patterns, teaching students to spin up independent, unbiased reviewer agents during code review and pull request workflows.

    \item \textbf{Prune Procedural Ceremony to Prevent Evaluation Fatigue:}
    The high omission rates of Goldfish phases (including Step 9 Mean Review, 11.2\% omitted, and Step 5 Comprehension, 12.1\% omitted) and the high negative utility of Step 7 (Readiness Check, 10 negative ratings) and Step 9 (13 negative ratings) demonstrate that excessive multi-step ceremony induces cognitive exhaustion. Trainers should streamline the Elephant--Goldfish workflow into 4 or 5 consolidated phases, eliminating bureaucratic rubber-stamp steps.

    \item \textbf{Train Context Hygiene and Artifact Passing:}
    Context amnesia was cited as a major weakness by 71.7\% of reports. Rather than expecting LLM agents to maintain conversational history across multi-hour sessions, courses should teach \textit{structured artifact passing}---using version-controlled Markdown design specifications (\texttt{proposal.md}) and machine-readable JSON schemas to pass state between agents.

    \item \textbf{Pair Agents with Deterministic Execution Harnesses:}
    The high human babysitting burden (62.0\%) highlights that agentic AI without automated verification is exhausting. Educators should teach students to bind LLM agents to deterministic local test harnesses (e.g., automated coverage scripts, linter gates) that provide objective ground truth without requiring continuous manual inspection.
\end{enumerate}

\end{document}